\pdfoutput=1  % serve per imporgli di andare in pdflatex, utile quando ci sono figure grosse in .eps, e arXiv chiede di convertirle in .pdf per farlo compilare in pdflatex

\def\virg#1{\textquoteleft #1\textquoteright}

\def\bds#1{\mathbf{#1}}

\def\rfr#1{Equation\,(\ref{#1})}
\def\rfrs#1#2{Equations\,(\ref{#1})--(\ref{#2})}

\def\eqi{\begin{equation}}
\def\eqf{\end{equation}}
\def\eqia{\begin{eqnarray}}
\def\eqfa{\end{eqnarray}}
\def\rp#1#2{\frac{#1}{#2}}
\def\lb#1{\label{#1}}

\def\bds#1{\boldsymbol{#1}}

\def\ton#1{\left(#1\right)}

\def\grf#1{\left\{#1\right\}}

\documentclass[a4paper, 11pt]{article}

\usepackage[english]{babel}
\usepackage[LGR,T1]{fontenc}
\usepackage[utf8]{inputenc}
\usepackage{w-greek}
\usepackage[nointegrals]{wasysym}
\usepackage{authblk}
\usepackage{abstract}
\usepackage{amsmath}
\usepackage{amsthm}
\usepackage{amscd}
\usepackage{amssymb}
\usepackage{dsfont}
\usepackage{xcolor}
\usepackage{graphicx}
\usepackage{epsfig}
\usepackage{xr-hyper}
\usepackage[pdfstartview=XYZ,
bookmarks=true,
colorlinks=true,
linkcolor=blue,
urlcolor=blue,
citecolor=blue,
pdftex,
bookmarks=true,
linktocpage=true, % makes the page number as hyperlink in table of content
hyperindex=true
]{hyperref}
\usepackage{starfont}
\usepackage{txfonts}
\usepackage[mathlines]{lineno}
\usepackage{tabularx}
\usepackage{booktabs}
\usepackage{fontawesome5}

\usepackage[round]{natbib} % per le ref con i nomi e le parentesi tonde
\newcommand*\patchAmsMathEnvironmentForLineno[1]{%
  \expandafter\let\csname old#1\expandafter\endcsname\csname #1\endcsname
  \expandafter\let\csname oldend#1\expandafter\endcsname\csname end#1\endcsname
  \renewenvironment{#1}%
     {\linenomath
      \postdisplaypenalty=0               % Elimina il numero extra a fine blocco
      \advance\linenopenalty by 10000     % Ignora i ritorni a capo vuoti standard
      \def\LN@bmath{}                    % Disattiva l'ancoraggio sulle righe vuote
      \csname old#1\endcsname}%
     {\csname oldend#1\endcsname\endlinenomath}%
}
\newcommand*\patchBothAmsMathEnvironmentsForLineno[1]{%
  \patchAmsMathEnvironmentForLineno{#1}%
  \patchAmsMathEnvironmentForLineno{#1*}%
}
\AtBeginDocument{%
  \patchBothAmsMathEnvironmentsForLineno{align}%
  \patchBothAmsMathEnvironmentsForLineno{flalign}%
  \patchBothAmsMathEnvironmentsForLineno{alignat}%
  \patchBothAmsMathEnvironmentsForLineno{gather}%
  \patchBothAmsMathEnvironmentsForLineno{multline}%
}
\allowdisplaybreaks[1]

\makeatletter
\DeclareRobustCommand\ref{%
    \@ifstar\@refstar\T@ref
  }%
  \DeclareRobustCommand\pageref{%
    \@ifstar\@pagerefstar\T@pageref
  }%
 \makeatother

\DeclareSymbolFont{greekletters}{LGR}{\familydefault}{m}{n}
\DeclareMathSymbol{\qA}{\mathord}{greekletters}{65}
\DeclareMathSymbol{\qB}{\mathord}{greekletters}{66}
\DeclareMathSymbol{\qG}{\mathord}{greekletters}{71}
\DeclareMathSymbol{\qD}{\mathord}{greekletters}{68}
\DeclareMathSymbol{\qE}{\mathord}{greekletters}{69}
\DeclareMathSymbol{\qZ}{\mathord}{greekletters}{90}
\DeclareMathSymbol{\qEt}{\mathord}{greekletters}{72}
\DeclareMathSymbol{\qTh}{\mathord}{greekletters}{74}
\DeclareMathSymbol{\qI}{\mathord}{greekletters}{73}
\DeclareMathSymbol{\qK}{\mathord}{greekletters}{75}
\DeclareMathSymbol{\qL}{\mathord}{greekletters}{76}
\DeclareMathSymbol{\qM}{\mathord}{greekletters}{77}
\DeclareMathSymbol{\qN}{\mathord}{greekletters}{78}
\DeclareMathSymbol{\qX}{\mathord}{greekletters}{88}
\DeclareMathSymbol{\qO}{\mathord}{greekletters}{79}
\DeclareMathSymbol{\qP}{\mathord}{greekletters}{80}
\DeclareMathSymbol{\qR}{\mathord}{greekletters}{82}
\DeclareMathSymbol{\qS}{\mathord}{greekletters}{83}
\DeclareMathSymbol{\qT}{\mathord}{greekletters}{84}
\DeclareMathSymbol{\qU}{\mathord}{greekletters}{85}
\DeclareMathSymbol{\qPh}{\mathord}{greekletters}{70}
\DeclareMathSymbol{\qCh}{\mathord}{greekletters}{81}
\DeclareMathSymbol{\qPs}{\mathord}{greekletters}{89}
\DeclareMathSymbol{\qOm}{\mathord}{greekletters}{87}
\DeclareMathSymbol{\qa}{\mathord}{greekletters}{97}
\DeclareMathSymbol{\qb}{\mathord}{greekletters}{98}
\DeclareMathSymbol{\qg}{\mathord}{greekletters}{103}
\DeclareMathSymbol{\qd}{\mathord}{greekletters}{100}
\DeclareMathSymbol{\qe}{\mathord}{greekletters}{101}
\DeclareMathSymbol{\qz}{\mathord}{greekletters}{122}
\DeclareMathSymbol{\qet}{\mathord}{greekletters}{104}
\DeclareMathSymbol{\qth}{\mathord}{greekletters}{106}
\DeclareMathSymbol{\qi}{\mathord}{greekletters}{105}
\DeclareMathSymbol{\qk}{\mathord}{greekletters}{107}
\DeclareMathSymbol{\ql}{\mathord}{greekletters}{108}
\DeclareMathSymbol{\qm}{\mathord}{greekletters}{109}
\DeclareMathSymbol{\qn}{\mathord}{greekletters}{110}
\DeclareMathSymbol{\qx}{\mathord}{greekletters}{120}
\DeclareMathSymbol{\qo}{\mathord}{greekletters}{111}
\DeclareMathSymbol{\qp}{\mathord}{greekletters}{112}
\DeclareMathSymbol{\qr}{\mathord}{greekletters}{114}
\DeclareMathSymbol{\fs}{\mathord}{greekletters}{99}       % ς final sigma
\DeclareMathSymbol{\qs}{\mathord}{greekletters}{115}       % σ (ς at end of word)
\DeclareMathSymbol{\qt}{\mathord}{greekletters}{116}
\DeclareMathSymbol{\qu}{\mathord}{greekletters}{117}
\DeclareMathSymbol{\qvf}{\mathord}{greekletters}{102}
\DeclareMathSymbol{\qch}{\mathord}{greekletters}{113}
\DeclareMathSymbol{\qps}{\mathord}{greekletters}{121}
\DeclareMathSymbol{\qom}{\mathord}{greekletters}{119}
\DeclareMathSymbol{\sui}{\mathord}{greekletters}{124}
\DeclareMathSymbol{\dig}{\mathord}{greekletters}{147}
\DeclareMathAccent{\uml}{\mathord}{greekletters}{34} % diairesis
\DeclareMathAccent{\umld}{\mathord}{greekletters}{35} % diairesis and acute accent
\DeclareMathAccent{\mcr}{\mathord}{greekletters}{31}
\DeclareMathAccent{\aca}{\mathord}{greekletters}{39} % acute accent
\DeclareMathAccent{\ga}{\mathord}{greekletters}{96} % grave accent
\DeclareMathAccent{\rb}{\mathord}{greekletters}{60} % rough breathing
\DeclareMathAccent{\smb}{\mathord}{greekletters}{62} % smooth breathing
\DeclareMathAccent{\ca}{\mathord}{greekletters}{126} % circonflex accent
\DeclareMathAccent{\carb}{\mathord}{greekletters}{64} %  circonflex accent and rough breathing
\DeclareMathAccent{\casb}{\mathord}{greekletters}{92} %  circonflex accent and smooth breathing
\DeclareMathAccent{\aarb}{\mathord}{greekletters}{86} %  acute accent and rough breathing
\DeclareMathAccent{\aasb}{\mathord}{greekletters}{94} %  acute accent and smooth breathing
\DeclareMathAccent{\garb}{\mathord}{greekletters}{67} %  grave accent and rough breathing
\DeclareMathAccent{\gasb}{\mathord}{greekletters}{95} %  grave accent and smooth breathing
\DeclareTextSymbol{\textquoteleft}{LGR}{28}      % virgolette: sinistra
\DeclareTextSymbol{\textquoteright}{LGR}{29}     % virgolette: destra

\definecolor{orcidlogocol}{rgb}{0.65, 0.807, 0.223}

\newcommand{\orcid}[1]{$\,$\href{https://orcid.org/#1}{\textcolor{orcidlogocol}{\faOrcid}}}

\title{
\textbf{On the Lense-Thirring effect and the star S301 in the Galactic Centre}
}

\author[]{
Lorenzo Iorio\,\orcid{0000-0003-4949-2694}
}

\affil[]{
\href{https://ror.org/01ehyh486}{Ministero dell' Istruzione e del Merito}
\\
Viale Unit\`{a} di Italia 68, I-70125, Bari, Italy \\ email: \href{mailto:lorenzo.iorio@libero.it}{\texttt{lorenzo.iorio@libero.it}}
}

\date{\today}
\providecommand{\keywords}[1]{keywords--- #1}

\begin{document}

\maketitle

\begin{center}
\section*{Abstract}
\end{center}
The general relativistic Lense-Thirring effect (LTE)  alters the motion of a test particle orbiting a rotating object with angular momentum $\bds{S}$. Recently, \citet{2026arXiv260712664E} discovered a new star, S301, \textcolor{black}{along an extremely eccentric orbit} within the stellar cluster surrounding the supermassive black hole (SMBH---\textcolor{black}{or megapyknon}) at the Galactic Centre (GC), suggesting that  its LT (LT)-induced orbital shifts could be measurable within a decade. Here, it is shown that it is challenging.  \textcolor{black}{The SMBH's spin---which is the source of the LTE---could be measured or well constrained if the measurement precision can be conservatively improved by  two orders of magnitude}. \\
\\
\keywords{Black holes (162); Galactic center (565); S stars(1421); General relativity (641)}\\

\section{The Lense-Thirring Effect and its Measurability with S301}
\textcolor{black}{Numerous studies in the literature have already investigated in great detail the relativistic effects—including the Lense-Thirring effect \citep{1918PhyZ...19..156L} (LTE)---exerted by the GC's SMBH on S-stars, particularly focusing on stars with orbits similar to S301 (see, e.g., \citep{2010ApJ...720.1303A,2015ApJ...809..127Z,2016ApJ...827..114Y,2017A&A...608A..60G,2020ApJ...904..186I} and references therein).}

For a generic orbital configuration and an arbitrary orientation of the primary's spin in space, the orbit-averaged Lense-Thirring (LT) rates of change are \citep{1975PhRvD..12..329B,1992PhRvD..45.1840D}
\begin{align}
\dot I_\mathrm{LT} \lb{ILT} &= \rp{2GS\bds{\hat{k}}\bds\cdot\bds{\hat{l}}}{c^2 a^3\ton{1-e^2}^{3/2}},\\[0.5cm]
\dot \qOm_\mathrm{LT} \lb{OLT} &= \rp{2GS\csc I\bds{\hat{k}}\bds\cdot\bds{\hat{m}}}{c^2 a^3\ton{1-e^2}^{3/2}},\\[0.5cm]
\dot \omega_\mathrm{LT} \lb{oLT} &= -\rp{2GS\bds{\hat{k}}\bds\cdot\ton{2\bds{\hat{h}} + \cot I\bds{\hat{m}}}}{c^2 a^3\ton{1-e^2}^{3/2}}.
\end{align}
In \rfrs{ILT}{oLT}, $G$ is the Newtonian constant of gravitation, $c$ is the speed of light in a vacuum, $S$ is the primary's angular momentum whose unit vector is $\bds{\hat{k}}$, while $a$, $e$ $I$, $\qOm$ and $\qom$ are the semimajor axis, the eccentricity, the inclination, the longitude of ascending node and the argument of periapis of the particle's orbit, respectively. The unit vectors $\bds{\hat{l}}=\grf{\cos\qOm,\sin\qOm, 0}$, $\bds{\hat{m}}=\grf{-\cos I\sin\qOm, 
\cos I \cos\qOm, \sin I}$ and $\bds{\hat{h}}=\grf{\sin I \sin\qOm, -\sin I \cos\qOm, \cos I}$ are mutually perpendicular. In particular,  $\bds{\hat{h}}$ is aligned with the orbital angular momentum while $\bds{\hat{l}}$ and $\bds{\hat{m}}$ lie in the orbital plane, being $\bds{\hat{l}}$ directed along the  line of the nodes which is the intersection of the orbital plane with the reference plane $\grf{x,y}$ of the coordinate system adopted \citep{2009ApJ...692.1075G,2017ApJ...837...30G}.  This plane coincides with the plane of the sky, tangent to the celestial sphere at the position of Sgr A$^\ast$, while the $z$-axis is directed along the  line of sight away from the observer, in agreement with the Thiele-Innes conventions \citep{1967pras.book.....V}.
Alternatively,  the in-plane precession 
\eqi
{\dot{\widetilde{\qom}}}:=\dot\qOm\cos I+\dot\qom
\eqf
is adopted instead of \rfr{oLT}, as done in \citep{2026arXiv260712664E}. It comprises both the precession  of the argument of periastron $\ton{\dot\qom}$ and the projection  of the nodal line precession rate $d\bds{\hat{l}}/dt$ onto $\hat{m}$, expressed as $\dot\qOm\cos I$.
For a Kerr black hole (BH) of mass $M$,  $S=\qch M^2 G/c$, where $-1\leq\qch\leq 1$ is its dimensionless spin parameter. By parameterizing the BH's spin axis in terms of its colatitude $\theta$, often dubbed inclination and denoted as  $i$, and  position angle $\phi$ as  $\bds{\hat{k}}=\grf{\sin\theta\cos\phi,\sin\theta\sin\phi,\cos\theta}$, \rfrs{ILT}{oLT} can be considered as functions of the three independent variables $\chi$, $\theta$ and $\phi$. 

The mass of the BH in Sgr A$^\ast$ is $M=4.297\times 10^6\,M_\odot$ implying that its Schwarzschild radius is $\mathcal{R}_\mathrm{S}=0.08$ astronomical units (au). The semimajor axis and the eccentricity of S301 are $a=686.6$ au $=8094\,\mathcal{R}_\mathrm{S}$   and $e=0.983$, so that its periastron distance is $r_\mathrm{p}=a\ton{1-e}=11.5$ au $=136\,\mathcal{R}_\mathrm{S}$ and its orbital period is $P=8.68$ yr. Furthermore, its inclination and node are  $I=124.09$ deg and $\qOm=73.8$ deg \citep{2026arXiv260712664E}. By calculating \rfrs{ILT}{oLT} with such physical and orbital parameters and treating $\theta$ and $\phi$ as unconstrained free parameters, one has
\begin{align}
\left|\dot I_\mathrm{LT}\right|^\mathrm{max} \lb{maxI}& = \left|\qch\right|\,0.006\,\mathrm{deg/yr}\,\ton{\phi_\mathrm{max}=253.8\,\mathrm{deg},\,\theta_\mathrm{max}=90\,\mathrm{deg}},\\[0.5cm]
\left|\dot \qOm_\mathrm{LT}\right|^\mathrm{max} \lb{maxO}& = \left|\qch\right|\,0.008\,\mathrm{deg/yr}\,\ton{\phi_\mathrm{max}=163.8\,\mathrm{deg},\,\theta_\mathrm{max}=145.9\,\mathrm{deg}},\\[0.5cm]
\left|\dot \qom_\mathrm{LT}\right|^\mathrm{max} \lb{maxo}& = \left|\qch\right|\,0.014\,\mathrm{deg/yr}\,\ton{\phi_\mathrm{max}=343.8\,\mathrm{deg},\,\theta_\mathrm{max}=142.8\,\mathrm{deg}},\\[0.5cm]
\left|{\dot{\widetilde{\qom}}}_\mathrm{LT}\right|^\mathrm{max} \lb{maxp}& = \left|\qch\right|\,0.013\,\mathrm{deg/yr}\,\ton{\phi_\mathrm{max}=343.8\,\mathrm{deg},\,\theta_\mathrm{max}=124.1\,\mathrm{deg}}.
\end{align}

In principle, the \textcolor{black}{averaged} LT signals can even vanish for certain BH's spin directions; it is
\begin{align}
\dot I_\mathrm{LT} \lb{minI}& = 0\,\ton{\phi_0=359.9\,\mathrm{deg},\,\theta_0=180\,\mathrm{deg}},\\[0.5cm]
\dot \qOm_\mathrm{LT} \lb{minO}& = 0\,\ton{\phi_0=204.6\,\mathrm{deg},\,\theta_0=62.9\,\mathrm{deg}},\\[0.5cm]
\dot \qom_\mathrm{LT} \lb{mino}& = 0\,\ton{\phi_0=2.5\,\mathrm{deg},\,\theta_0=54.2\,\mathrm{deg}},\\[0.5cm]
{\dot{\widetilde{\qom}}}_\mathrm{LT} \lb{minp}& = 0\,\ton{\phi_0=25.4\,\mathrm{deg},\,\theta_0=42.1\,\mathrm{deg}}.
\end{align}

Existing independent constraints \citep{2018A&A...618L..10G,2022ApJ...930L..16E,2024ApJ...964L..26E,2024MNRAS.527..428D} on the orientation of the spin axis suggest that $20\,\mathrm{deg}\lesssim\theta\lesssim 40$ deg, and $106\,\mathrm{deg}\lesssim\phi\lesssim 137$ deg. They imply 
\begin{align}
0.001\,\mathrm{deg/yr}\lb{bullo1}\lesssim \rp{\dot I_\mathrm{LT}}{\qch}\lesssim  0.003\,\mathrm{deg/yr},\\[0.5cm]
0.004\,\mathrm{deg/yr}\lesssim \rp{\dot \qOm_\mathrm{LT}}{\qch}\lesssim  0.005\,\mathrm{deg/yr},\\[0.5cm]
0.012\,\mathrm{deg/yr}\lesssim \rp{\dot \qom_\mathrm{LT}}{\qch}\lesssim  0.013\,\mathrm{deg/yr},\\[0.5cm]
0.009\,\mathrm{deg/yr}\lb{bullo4}\lesssim  \rp{{\dot{\widetilde{\qom}}}_\mathrm{LT}}{\qch}\lesssim  0.011\,\mathrm{deg/yr}.
\end{align}
According to recent independent determinations \citep{2024MNRAS.527..428D},  the dimensionless spin parameter of Sgr A$^\ast$ is estimated to be of the order of $\left|\qch\right|\approx 0.9$.
\citet{2026arXiv260712664E} determined $I$, $\qOm$ and $\qom$ from astrometric measurements with a \textit{formal} fit accuracy of approximately $\approx 1-3$ degrees over 4 years, \textcolor{black}{implying naive precession uncertainties as large as $\approx 0.25-0.75$ deg/yr. Comparing these figures with the upper bounds of \rfrs{bullo1}{bullo4}, a $\approx 10\%$ measurement of the averaged LT precessions would require a two-order-of-magnitude improvement in observational accuracy. If the actual magnitudes of the LT precessions are smaller, a correspondingly greater increase in accuracy will be required. It is beyond the scope of this article to perform detailed simulations aimed at verifying the feasibility of such accuracy improvements. Furthermore, strictly connected to the observational accuracy issue, there is the challenge of correctly predicting the magnitude of the LTE for S301's orbital elements.}
First and foremost, the dependence of the LTE on the BH's spin orientation---which remains poorly constrained---poses a significant challenge to making precise predictions for S301; indeed, for certain directions of $\bds{\hat{k}}$, the LT orbital precessions could even vanish completely, as per \rfrs{minI}{minp}. \textcolor{black}{On the other hand, according to \rfrs{minI}{minp}, the precessions of $I$, $\qOm$, $\qom$ and $\widetilde{\qom}$ do not vanish simultaneously for the same orientation of $\bds{\hat{k}}$. If one of them vanishes, the other three effects do not. In principle, this may help diversify the methods used to measure the LTE.} Even assuming \textcolor{black}{some of} these precessions are non-vanishing, there is no guarantee that the BH's spin is aligned with one of the directions that maximize them, as in \rfrs{maxI}{maxp}. 

In principle, the most favorable scenario would occur with the periastron precession $\dot\qom$ or its in-plane counterpart ${\dot{\widetilde{\qom}}}$. However, this is also affected by the Schwarzschild precession
\eqi
\dot\qom_\mathrm{Schw} = {\dot{\widetilde{\qom}}}_\mathrm{Schw} = \rp{6\qp GM}{P c^2 a\ton{1-e^2}}\lb{periS}
\eqf
which is independent of $S$ and nominally amounts to $0.23$ deg/yr. Consequently, even if the cumulative shift $\qD\qom$ could eventually be determined with sufficient precision, one would still need to model the Schwarzschild precession accurately enough to subtract it from the measured periastron precession without biasing the LT contribution. At present, we remain far from achieving this goal, given that $\dot\qom_\mathrm{Schw}$ for S301 has been  measured  with an accuracy of a mere $93\%$ on a \virg{solve-for} scaling parameter $f_\mathrm{SP}$ of \rfr{periS} which equals unity in general relativity and zero in Newtonian mechanics \citep{2026arXiv260712664E}. Even when accounting for recent constraints derived from the S2 star and other S-type stars \citep{2017PhRvL.118u1101H,2020A&A...636L...5G,2022A&A...657L..12G}, the per cent error in the Schwarzschild periastron precession is of the order of $19-14\%$, implying an uncertainty of approximately $0.04-0.03$ deg/yr for S301. Furthermore, the orbital parameters $P$, $a$ and $e$ entering \rfr{periS} are currently known with a \textit{formal} fractional uncertainty of the order of $\approx  10^{-3}-10^{-2}$ \citep{2026arXiv260712664E}. \textcolor{black}{By analytically propagating these errors using the standard approach  in \rfr{periS}, one obtains} a mismodeling in the predicted Schwarzschild precession \textcolor{black}{of about} $\qd\dot\qom_\mathrm{Schw}\approx 0.01-0.002\,\mathrm{deg/yr}$.  

\citet{2026arXiv260712664E} argue that since they were able to measure the Schwarzschild periastron precession of S2---which is on the order of $0.012$ deg/yr, with an uncertainty of $19-14\%$ (corresponding to $\approx 0.002-0.001$ deg/yr)---it should be feasible to detect the LT periastron precession of the star S301, whose maximum possible value is estimated to be approximately $0.01$ deg/yr. However, as previously noted, there is no guarantee that it actually attains this maximum value. Furthermore, in the case of S2, there were no competing contributions to its periastron precession, as the LTE for this star is far too small to be detectable. For another analysis, see \citet{2026arXiv260724931P}. It focuses primarily on the LTE on the longitude of the ascending node $\qOm$, not impacted by the Schwarzschild contribution. \citet{2026arXiv260724931P} propose utilizing the resulting effects for S301 and S2, taking their ratio to eliminate the uncertainty associated with $\qch$, which would thus cancel out. However, as shown in \rfr{minO}, the LTE on the node is generally even smaller than  ${\dot{\widetilde{\qom}}}_\mathrm{LT}$; furthermore, for S2, the LTE remains well beyond current detection capabilities. In addition, the study by \citet{2026arXiv260724931P} suffers from the same fundamental issue previously highlighted: the impossibility of obtaining an accurate prediction for the expected LTE due to the uncertainty affecting the orientation of the spin of Sgr A$^\ast$. Subsequently, \citet{2026arXiv260724931P} also consider the in-plane precession, examining the ratio of the LT precession of the node to the latter. However, they do not address the issue of the accuracy with which the Schwarzschild precession can be calculated and subtracted from ${\dot{\widetilde{\qom}}}$.

\textcolor{black}{Thus far, the focus has been on the averaged precessions of the Keplerian orbital elements, which can be inferred from direct astrometric measurements of right ascension (RA) and declination (DEC). However, for an S-star like S301, spectroscopic measurements yielding the stellar radial velocity are also available from the Extremely Large Telescope (ELT). In particular, since most of the relativistic imprint occurs during the periastron passage, one could consider selected instantaneous measurements taken near the periastron rather than the net averaged shift of the radial velocity over a full orbit. Unfortunately, the radial velocity is affected by both the Schwarzschild and the LT effects. Consequently, from this perspective, it suffers from the same drawback previously discussed regarding the periastron. Regarding the LT effect, the same issue affecting the orbital precessions arises. Indeed, it turns out that both the instantaneous and average LT shifts of the radial velocity depend on the spin-orbit configuration through coefficients depending on the angles between $\bds{\hat{k}}$ and the orbital unit vectors $\bds{\hat{l}}$, $\bds{\hat{m}}$ and $\bds{\hat{h}}$ \citep{2017MNRAS.472.2249I}.}
\section{\textcolor{black}{Summary and Overview}}
\textcolor{black}{
The primary obstacle to a realistic assessment of whether the LTE can be measured for the star S301 lies in the difficulty of reliably predicting its magnitude. Indeed, this effect depends crucially on the spin-orbit configuration of the SMBH and the star. Currently, the spin direction of the former is loosely, if at all, constrained by existing data. Consequently, it is only possible to calculate the maximum value that the LT orbital precessions would reach for certain spatial orientations, given that they can also vanish---though not simultaneously---for other directions. Considering the currently allowable ranges for the black hole's spin direction and the corresponding maximum values of the LT orbital precessions, a two-order-of-magnitude improvement in experimental accuracy would be required for a $10\%$ measurement. Naturally, should the actual LTE magnitudes be smaller, a correspondingly greater increase in accuracy would be necessary. The same challenge persists even if the radial velocity is considered instead of the precessions of the Keplerian orbital elements, as its LT-induced variation likewise depends on the spin-orbit configuration.
}

\textcolor{black}{While the inclination and the longitude of the ascending node exhibit only the LT precession, the periastron and radial velocity also vary due to the Schwarzschild component of the SMBH's gravitational field. This introduces the challenge of modeling the latter effect with sufficient accuracy to confidently subtract it from the measured total, thereby isolating the LTE. Currently, the mismodeled term of the Schwarzschild periastron precession is roughly of the same order of magnitude as the maximum value of the LT precession. Whether this accuracy will suffice remains uncertain---especially in view of potential future improvements---since the actual magnitude of the LT periastron precession cannot be reliably calculated.}
\section*{Data availability}
No new data were generated or analysed in support of this research.
\section*{Conflict of interest statement}
I declare no conflicts of interest.
\section*{Funding}
This research received no external funding.
\section*{Acknowledgements}
I gratefully thanks an anonymous referee for useful comments which contributed to improve the manuscript.
%\textcolor{black}{I am grateful M. Efroimsky for important remarks and critical observations.}
%I am grateful to D. Kucharski for having provided me with important information on the measurement techniques of the spin axes of SLR satellites.

\bibliography{Megabib}{}
\end{document}